\documentclass[10pt,final,technote]{IEEEtran}
\usepackage{amsmath,amsfonts,amssymb}
\usepackage{array}
\usepackage{multirow}
\usepackage[caption=false,font=footnotesize]{subfig}
\usepackage{textcomp}
\usepackage{stfloats}
\usepackage{verbatim}
\usepackage{graphicx}
\usepackage{cite}
\usepackage{microtype}
\usepackage{xcolor}
\usepackage{balance}
\usepackage{hyperref} 

\urldef{\CodeRepoURL}\url{https://github.com/ZiweiWan/Code_DRL_MA_adaptivePP_CE}
\ifdefined\CLEANVERSION
  
\else
  
\fi

\begin{document}
\bstctlcite{IEEEexample:BSTcontrol}

\title{Deep Reinforcement Learning-Enabled Adaptive Pilot Placement and Channel Extrapolation for Movable Antenna Systems}

\author{Cheng Zhen, Ziwei Wan~\IEEEmembership{Member,~IEEE}, Anwen Liao, Nikola Zlatanov~\IEEEmembership{Senior Member,~IEEE}, and Zhen Gao,~\IEEEmembership{Senior Member,~IEEE}

\thanks{The codes about this work are available at \CodeRepoURL.}

\thanks{\em Corresponding authors: Ziwei Wan and Zhen Gao.}

\thanks{This work was supported in part by the Natural Science Foundation of Shandong Province under Grant ZR2025QA30,  in part by the National Natural Science Foundation of China (NSFC) under Grant 62471036, in part by Beijing Natural Science Foundation under Grant L242011 and QY26245, and in part by the Fundamental Research Funds for the Central Universities.}

\thanks{Cheng Zhen and Ziwei Wan are with the Yangtze Delta Region Academy, BIT (Jiaxing), Jiaxing 314019, China (e-mail: \{3220253263, ziweiwan\}@bit.edu.cn).}

\thanks{Anwen Liao is with the School of Information and Communication, Guilin University of Electronic Technology (GUET), Guilin 541004, China (e-mail: liaoanwen@guet.edu.cn).}

\thanks{N. Zlatanov is with the Faculty of Computer Science
and Software Engineering, Innopolis University, Innopolis, Russia. (e-mail: n.zlatanov@innopolis.ru).}

\thanks{Zhen Gao is with Beijing Institute of Technology (BIT), Zhuhai 519088, China, also with the State Key Laboratory of CNS/ATM, Beijing 100081, China, also with the MIIT Key Laboratory of Complex-Field Intelligent Sensing, Beijing 100081, China, also with the Advanced Technology Research Institute, BIT, Jinan 250307, China, also with the Yangtze Delta Region Academy, BIT, Jiaxing 314019, China, also with Zhengzhou Research Institute, BIT, Zhengzhou 450000, China, and also with Chongqing Innovation Center, BIT, Chongqing 401100, China (e-mail: gaozhen16@bit.edu.cn).}
}

\maketitle

\begin{abstract}
The movable antenna (MA) system exploits spatial diversity via dense candidate ports, yet acquiring full-port channel state information (CSI) incurs prohibitive pilot overhead.
We propose a two-stage framework comprising a deep reinforcement learning-based adaptive pilot placement network (APN) and a noise-adaptive channel extrapolation network (CEN).
Based on fixed-anchor measurements, APN selects the additional pilot positions, and CEN recovers full-port CSI from the acquired sparse, noisy measurements using cross-attention, noise-adaptive normalization, and depthwise convolution.
Across the tested signal-to-noise ratio and observation-budget grid, APN attains the lowest average fused normalized mean squared error (NMSE) among the six placement strategies, with a maximum pointwise gain of $4.765$\,dB over fully random pilot placement.
Under identical random pilot masks and noise-aware training, CEN improves the masked NMSE by up to $0.658$\,dB over a matched learning-based extrapolation baseline while using $19.4\%$ fewer parameters.
\end{abstract}

\section{Introduction}
\label{sec:introduction}
As wireless networks evolve toward greater intelligence and adaptability~\cite{li2026embodied,liu2025nearspace}, movable antenna (MA) systems offer a flexible antenna architecture with additional spatial degrees of freedom.
A radiating element can move, or equivalently switch, among a dense set of candidate ports distributed over a compact surface.
This spatial agility allows the antenna to access port locations with more favorable propagation conditions, with performance gains supported by analytical modeling and prototype experiments~\cite{zhuModelingPerformanceAnalysis2024,dong2026movable}.

A growing body of work has demonstrated the potential of MA across diverse communication tasks, including joint antenna-position, radiation-pattern, and precoding optimization~\cite{li2026tridomain}, near-field channel estimation and localization~\cite{sun2026nearfield}, and joint channel acquisition and transmission design~\cite{zhang2026deep}.
These applications motivate efficient acquisition of channel state information (CSI) over the candidate port grid.
High-resolution two-dimensional (2D) MA deployments can contain hundreds or thousands of candidate ports, making full-port pilot acquisition costly.
Limited radio-frequency (RF) chains restrict simultaneous port measurements, so exhaustive probing incurs substantial training and switching overhead.
Consequently, practical MA systems require full-port CSI recovery from sparse port observations.

To address this challenge, existing channel extrapolation methods can be broadly categorized into model-based and deep learning (DL) approaches.
Traditional model-based methods exploit angular- and delay-domain sparsity or analytical spatial-correlation priors to recover channel information from limited measurements~\cite{gao2023integrated,wan2021holographic,xiao2024channel,feng2026deepa,wan2026ocdm}.
However, their effectiveness can deteriorate when the assumed priors are inaccurate or the observation ratio is very low.
More recently, DL-based channel extrapolation has emerged as a promising alternative by casting CSI recovery as an image-inpainting or masked-reconstruction problem, with representative works including self-supervised learning network (SSNet)~\cite{gao2026ssnet}, asymmetric graph masked autoencoder~\cite{zhang2024learninginduced}, and diffusion-based methods~\cite{tang2025accurate}.

Beyond the reconstruction method, the spatial sampling pattern also affects channel acquisition accuracy. New et al. analyze the tradeoff between sampling spacing, reconstruction accuracy, and measurement overhead in fluid antenna systems~\cite{new2025oversampling}. Feng et al. compare different measurement-position patterns and report improved channel estimation with a uniform planar array-shaped layout~\cite{feng2026deepa}. These findings motivate the design of measurement locations under a limited observation budget. Kim et al. use deep reinforcement learning (DRL) to optimize pilot allocation for reconfigurable intelligent surface-aided channel estimation~\cite{kim2023deep}. For MA channel acquisition, we develop a DRL policy that uses anchor observations to jointly select measurement ports on a 2D grid under a fixed observation budget.

Specifically, we propose a framework for adaptive pilot placement and channel extrapolation in MA, where DRL is used to optimize pilot placement. The framework consists of two synergistic modules, (i)~an \textit{adaptive pilot placement network} (APN) that scores candidate ports from anchor observations, and (ii)~a noise-adaptive \textit{channel extrapolation network} (CEN) that reconstructs the full-port CSI from sparse, noisy measurements.
The two networks are trained in two core stages, with reconstruction quality providing the reward for learning pilot placement. A subsequent lightweight adaptation fine-tunes CEN on masks produced by the frozen APN.
The main contributions are summarized below.

\begin{itemize}
\item We formulate the pilot placement in MA as a budget-constrained active sensing problem and design an APN that jointly selects the additional ports from anchor observations.
Cross-attention scores candidate ports from the anchor features, while feature-wise linear modulation (FiLM) conditions the scores on the observation budget.

\item We design a Transformer-based CEN with $O(NK)$ cross-attention decoding in place of $O(N^2)$ full-grid self-attention.
Noise-adaptive layer normalization (AdaLN) and depthwise-convolutional feed-forward blocks (ConvFFN) incorporate noise information and local spatial structure.

\item We use a two-stage core training strategy that first pretrains CEN and then optimizes APN directly from the frozen CEN's reconstruction reward, avoiding exhaustive optimal-subset labels. A lightweight post-training adaptation then fine-tunes CEN on APN-selected masks.
Controlled comparisons, ablations, and channel mismatch tests evaluate accuracy, computational cost, and robustness.
\end{itemize}

\textit{Notation:} Matrices and column vectors are denoted by bold upper-case and lower-case letters.
Sets are denoted by calligraphic letters.
$(\cdot)^T$ denotes transpose.
$\mathbf{I}_M$ is the identity, and $\|\cdot\|_F$ is the Frobenius norm.
$\mathcal{CN}(\mathbf{0}, \sigma^2 \mathbf{I}_M)$ denotes an $M$-dimensional circularly symmetric complex Gaussian distribution.
$\mathcal{U}[a,b]$ is the uniform distribution within $[a,b]$.
$\odot$ denotes element-wise multiplication.

\section{System Model}
\label{sec:system_model}

\begin{figure}[t]
	\centering
	\includegraphics[width=\linewidth,trim=72pt 117pt 164pt 185pt,clip]{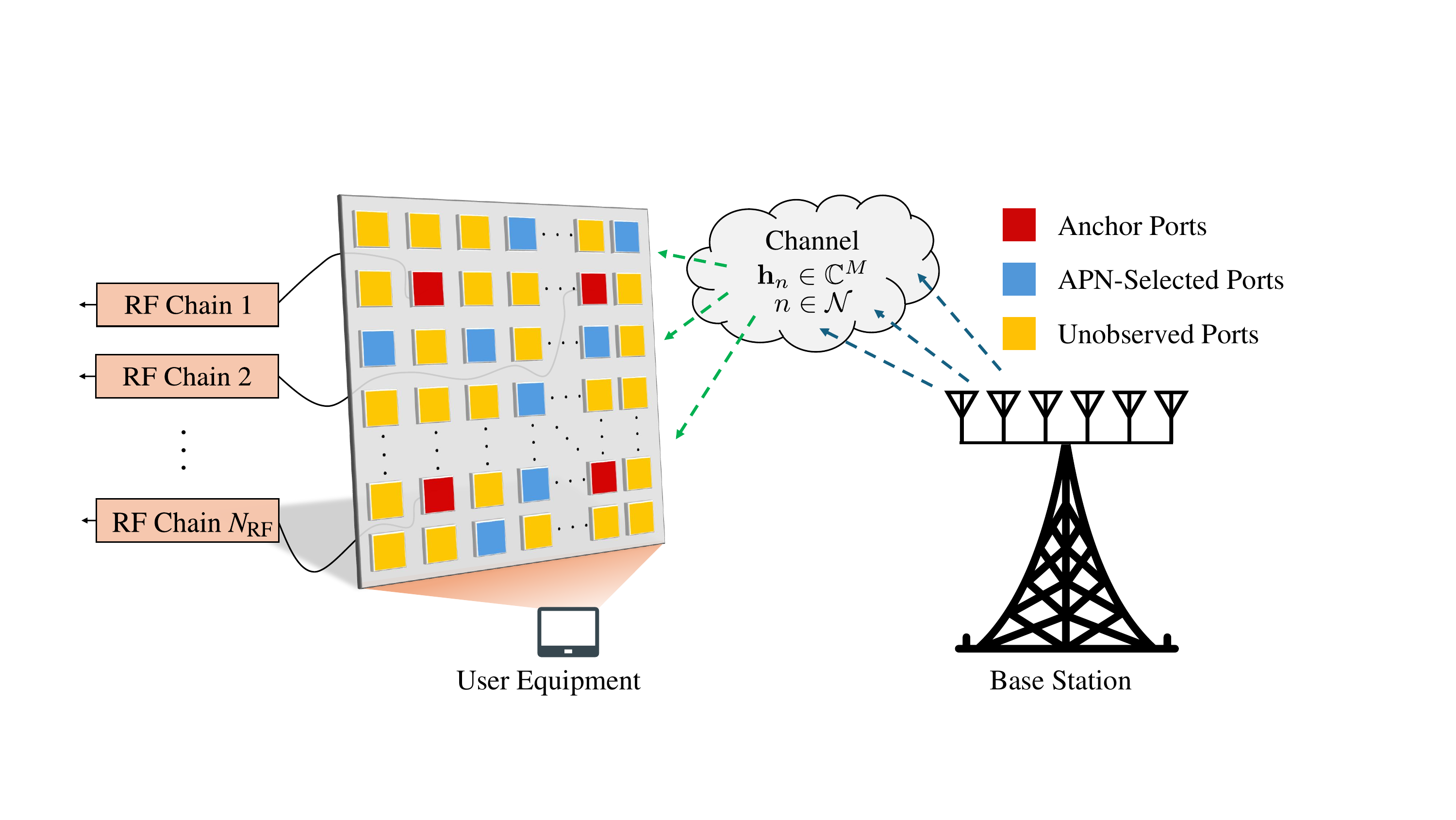}
	\caption{Illustration of the MA system model.}
	\label{fig:system_model}
\end{figure}

As illustrated in Fig.~\ref{fig:system_model}, we consider a narrowband downlink system in which a base station (BS) equipped with an $M$-element half-wavelength-spaced uniform linear array (ULA) serves a user equipment (UE) employing an MA system.
The UE has $N_{\mathrm{RF}}\ll N$ RF chains and thus can sound only a small subset of ports simultaneously. The MA movement region is discretized into $N=N_xN_y$ candidate ports on an $N_x\times N_y$ rectangular grid with inter-port spacing $\delta$.
The port index set is $\mathcal{N} = \{1, \ldots, N\}$.
The ports are numbered in row-major order.
For port $n$, $i_x(n)=\lfloor(n-1)/N_y\rfloor$ and $i_y(n)=(n-1)\bmod N_y$ are its zero-based grid indices along the $x$- and $y$-directions.
Its physical position relative to the grid center is
\begin{equation}
\mathbf p_n=\delta
\left[i_x(n)-\frac{N_x-1}{2},
i_y(n)-\frac{N_y-1}{2}\right]^T\in\mathbb R^2.
\label{eq:port_position}
\end{equation}

The channel between the BS and the $n$-th MA port $\mathbf h_n \in \mathbb{C}^{M}$ is modeled as the superposition of a possible line-of-sight (LoS) component and clustered scattered rays.
 It is expressed as
\begin{equation}
	\mathbf{h}_n = \eta_{\rm L}\mathbf{h}^{\rm LoS}_n
	+\eta_{\rm S}\sum_{c=1}^{C}\sum_{r=1}^{R}
	\alpha_{c,r}\mathbf{a}(\theta_{c,r})
	e^{j\frac{2\pi}{\lambda}\mathbf{u}_{c,r}^{T}\mathbf{p}_n},
	\quad n \in \mathcal{N},
	\label{eq:channel_model}
\end{equation} 
where $j=\sqrt{-1}$ is the imaginary unit, $\lambda$ is the carrier wavelength, and $C$ and $R$ denote the numbers of clusters and rays per cluster.
$\alpha_{c,r}$ and $\theta_{c,r}$ denote the complex gain and BS-side azimuth angle of departure of ray $(c,r)$, respectively.
Each ray has complex gain $\alpha_{c,r}=\sqrt{P_c/R}\,e^{j\xi_{c,r}}$, where $P_c$ denotes the normalized power of cluster $c$, satisfying $\sum_{c=1}^{C}P_c=1$, and $\xi_{c,r}$ is the initial phase of ray $(c,r)$.
The BS steering vector and MA-side direction vector are given by
\begin{equation}
\begin{aligned}
	\bigl[\mathbf a(\theta_{c,r})\bigr]_m &= e^{j\pi(m-1)\sin\theta_{c,r}},\quad m=1,\ldots,M,\\
\mathbf u_{c,r} &= [\cos\varphi_{c,r}\sin\psi_{c,r},\sin\varphi_{c,r}\sin\psi_{c,r}]^T,
\end{aligned}
\label{eq:ray_responses}
\end{equation}
where $\varphi_{c,r}$ and $\psi_{c,r}$ denote the MA-side azimuth and zenith angles of arrival, respectively.

For a LoS link, $\mathbf h_n^{\rm LoS}=\mathbf a(\theta_{\rm L})e^{j(2\pi/\lambda)\mathbf u_{\rm L}^{T}\mathbf p_n}$, where $\theta_{\rm L}$ is the LoS azimuth angle of departure at the BS, while $\varphi_{\rm L}$ and $\psi_{\rm L}$ are the azimuth and zenith angles of arrival at the MA, respectively. The corresponding MA-side LoS direction vector is $\mathbf u_{\rm L}=[\cos\varphi_{\rm L}\sin\psi_{\rm L},\sin\varphi_{\rm L}\sin\psi_{\rm L}]^T$. The LoS and scattered components are weighted by $\eta_{\rm L}=\sqrt{\kappa/(\kappa+1)}$ and $\eta_{\rm S}=1/\sqrt{\kappa+1}$, respectively, where $\kappa$ is the linear Rician factor.
For non-line-of-sight (NLoS) links, only scattered rays contribute, with $\eta_{\rm L}=0$ and $\eta_{\rm S}=1$.
 
\section{Proposed Channel Acquisition Framework}
\label{sec:proposed_solution}

\begin{figure*}[t]
	\centering
	\setlength{\abovecaptionskip}{2pt}
	\includegraphics[width=0.99\linewidth,trim=14.5pt 88.5pt 135.5pt 104.5pt,clip]{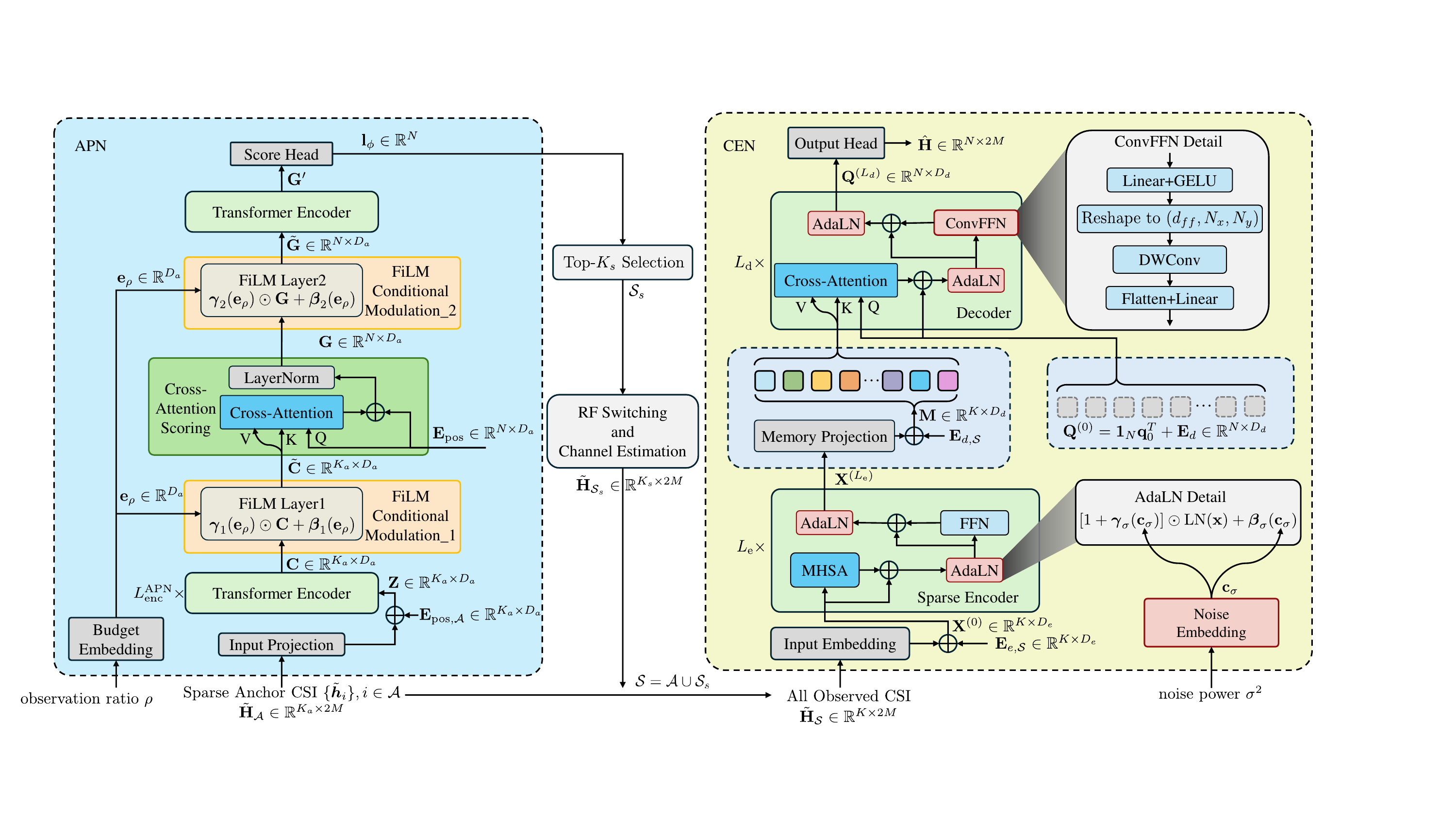}
	\caption{Proposed channel acquisition framework. APN selects additional ports from anchor observations and the observation budget, and CEN reconstructs full-port CSI through sparse encoding and noise-conditioned cross-attention decoding.}
	\label{fig:architecture}
\end{figure*}

The proposed acquisition framework is illustrated in Fig.~\ref{fig:architecture}.
The total budget $K$ comprises $K_a$ fixed anchors and $K_s=K-K_a$ additional ports, with observation ratio $\rho=K/N$.
With a fixed orthogonal pilot length $T_p\ge M$, $\rho$ serves as the common observation budget.

After least-squares pilot processing, each sounded port $n$ yields
\begin{equation}
	\tilde{\mathbf{h}}_n = \mathbf{h}_n + \mathbf{z}_n,
	\quad \mathbf{z}_n \sim \mathcal{CN}(\mathbf{0}, \sigma^2 \mathbf{I}_M),
	\label{eq:noisy_observation}
\end{equation}
where $\sigma^2$ is the effective noise variance per complex channel coefficient.
Under unit-power channel normalization, the signal-to-noise ratio (SNR) satisfies $\mathrm{SNR}_{\rm dB}=10\log_{10}(1/\sigma^2)$.
The anchor set $\mathcal{A}=\{i_1,\ldots,i_{K_a}\}$ is sounded first.
Based only on its observations and $\rho$, the APN selects $\mathcal S_s$, with $|\mathcal S_s|=K_s$, before those ports are sounded. The CEN then reconstructs the full channel from observations over $\mathcal S=\mathcal A\cup\mathcal S_s$.

For neural processing, interleaving the real and imaginary parts of each $\mathbf h_n$ gives $\mathbf H\in\mathbb R^{N\times2M}$.
For any $\mathcal I\subseteq\mathcal N$, $\tilde{\mathbf H}_{\mathcal I}\in\mathbb R^{|\mathcal I|\times2M}$ denotes the corresponding noisy observation rows.

\subsection{Adaptive Pilot Placement Network}
\label{sec:apn}

The APN $f_\phi$, parameterized by $\phi$, maps the anchor observations $\tilde{\mathbf H}_{\mathcal A}\in\mathbb R^{K_a\times2M}$ and budget ratio $\rho$ to candidate-port logits $\mathbf l_\phi$. At inference, the selected ports are
\begin{equation}
	\mathbf l_\phi=f_\phi\!\left(\tilde{\mathbf H}_{\mathcal A},\rho\right),
	\quad
	\mathcal S_s=\operatorname{TopK}_{K_s}
	\!\left(\mathbf l_\phi,\mathcal N\setminus\mathcal A\right),
\label{eq:active_selection}
\end{equation}
where $\operatorname{TopK}_{K_s}$ retains the $K_s$ highest-scoring ports outside $\mathcal A$. The APN always receives $K_a$ anchor observations, while the number $K_s$ of additional ports varies with the observation budget.

\subsubsection{Input Projection and 2D Positional Encoding}
The anchor observations are projected row-wise and augmented with 2D positional encodings
\begin{equation}
	\mathbf{Z} = f_{\mathrm{proj}}(\tilde{\mathbf{H}}_{\mathcal{A}}) + \mathbf{E}_{\mathrm{pos},\mathcal{A}} \in \mathbb{R}^{K_a \times D_a},
	\label{eq:apn_input}
\end{equation}
where $f_{\mathrm{proj}}(\mathbf x)=\operatorname{GELU}(\operatorname{LN}(\mathbf W_p\mathbf x+\mathbf b_p))$ acts on each port vector, with layer normalization (LN) and Gaussian error linear unit (GELU) activation, and $\mathbf{E}_{\mathrm{pos},\mathcal{A}}$ stacks $\mathbf{e}_{\mathrm{pos}}(i_j)^T$ for the anchor ports.
The fixed encoding $\mathbf{e}_{\mathrm{pos}}(i) \in \mathbb{R}^{D_a}$ is derived from the   discrete row/column indices  of port $i$
\begin{equation}
	\mathbf{e}_{\mathrm{pos}}(i) =
	\bigl[\mathbf{e}_x(i)^T,\, \mathbf{e}_y(i)^T\bigr]^T \in \mathbb{R}^{D_a},
	\label{eq:2d_sincos_pe}
\end{equation}
where $\omega_k = 10000^{-2k/D_a}$ for $k=0,\ldots,D_a/4-1$, and
\begin{align}
	[\mathbf{e}_x(i)]_{2k}   &= \sin(\omega_k i_x(i)), \quad [\mathbf{e}_x(i)]_{2k+1} = \cos(\omega_k i_x(i)), \notag \\
	[\mathbf{e}_y(i)]_{2k}   &= \sin(\omega_k i_y(i)), \quad [\mathbf{e}_y(i)]_{2k+1} = \cos(\omega_k i_y(i)), \notag
\end{align}
with $\mathbf{e}_x(i), \mathbf{e}_y(i) \in \mathbb{R}^{D_a/2}$ and zero-based component indices.
The positional encoding uses the same grid-index functions as~\eqref{eq:port_position}, evaluated at port $i$.
The first half of the embedding encodes the row index and the second half encodes the column index with interleaved sine/cosine pairs.

\subsubsection{Transformer Encoding of Anchors}
The token matrix $\mathbf{Z} \in \mathbb{R}^{K_a \times D_a}$ is processed by $L_{\text{enc}}^{\text{APN}}$ standard Transformer encoder layers~\cite{vaswani2017attention}
\begin{equation}
	\mathbf{C} = \operatorname{TransEnc}^{(L_{\text{enc}}^{\text{APN}})}(\mathbf{Z}) \in \mathbb{R}^{K_a \times D_a},
	\label{eq:apn_encoder}
\end{equation}
where $\mathbf C$ represents the joint anchor context.

\subsubsection{Budget-Aware FiLM}
To handle variable observation budgets with one model, $\rho$ is embedded by a multilayer perceptron (MLP)
\begin{equation}
\mathbf{e}_\rho = \operatorname{MLP}_{\mathrm{budget}}(\rho) \in \mathbb{R}^{D_a}.
	\label{eq:budget_embed}
\end{equation}
The anchor context $\mathbf{C}$ is then adaptively modulated using FiLM
\begin{equation}
	\tilde{\mathbf{C}} = \boldsymbol{\gamma}_1(\mathbf{e}_\rho) \odot \mathbf{C} + \boldsymbol{\beta}_1(\mathbf{e}_\rho) \in \mathbb{R}^{K_a \times D_a},
	\label{eq:film}
\end{equation}
where $\boldsymbol{\gamma}_1(\cdot)$ and $\boldsymbol{\beta}_1(\cdot)$ are affine projections initialized so that FiLM starts as the identity map. The scale and shift vectors are broadcast across token rows.
This operation exposes the observation budget to the anchor features used for candidate scoring.

\subsubsection{Cross-Attention Grid Scoring}
The positional encodings of all $N$ ports serve as queries, while the budget-modulated anchor context $\tilde{\mathbf{C}}$ provides keys and values
\begin{equation}
	\mathbf{G} = \operatorname{LN}\!\big(
	\operatorname{CrossAttn}(\mathbf{E}_{\mathrm{pos}},\, \tilde{\mathbf{C}},\, \tilde{\mathbf{C}})
	+ \mathbf{E}_{\mathrm{pos}} \big) \in \mathbb{R}^{N \times D_a},
	\label{eq:cross_attn}
\end{equation}
where $\mathbf{E}_{\mathrm{pos}}\in\mathbb R^{N\times D_a}$ contains the full-grid positional encodings.
A second FiLM layer further modulates the grid features
\begin{equation}
	\tilde{\mathbf{G}} = \boldsymbol{\gamma}_2(\mathbf{e}_\rho) \odot \mathbf{G} + \boldsymbol{\beta}_2(\mathbf{e}_\rho) \in \mathbb{R}^{N \times D_a},
	\label{eq:film2}
\end{equation}
where $\boldsymbol{\gamma}_2(\mathbf e_\rho),\boldsymbol{\beta}_2(\mathbf e_\rho)\in\mathbb R^{D_a}$ are the second FiLM scale and shift vectors.
The modulated features are then passed through a single-layer Transformer encoder for inter-position reasoning
\begin{equation}
	\mathbf{G}' = \operatorname{TransEnc}^{(1)}(\tilde{\mathbf{G}}) \in \mathbb{R}^{N \times D_a},
	\label{eq:grid_refiner}
\end{equation}
which aggregates information across candidate ports before scoring.
Finally, an MLP produces a scalar logit per port
\begin{equation}
	\mathbf{l}_\phi = \operatorname{MLP}_{\mathrm{score}}(\mathbf{G}') \in \mathbb{R}^{N},
	\quad l_{\phi,i} = -\infty \quad \forall\, i \in \mathcal{A}.
\label{eq:logits}
\end{equation}
Anchor positions are masked with $-\infty$, and the $K_s$ highest-logit ports form $\mathcal{S}_s$ during inference.

\subsection{Channel Extrapolation Network}
\label{sec:cen}

\begingroup
\subsubsection{Input and Conditioning}
Given $\tilde{\mathbf H}_{\mathcal S}$, $\mathcal S$, and $\sigma^2$, CEN reconstructs $\hat{\mathbf H}\in\mathbb R^{N\times2M}$ using a sparse encoder and a cross-attention decoder.
The observed CSI is embedded as
\begin{equation}
\mathbf X^{(0)}=\tilde{\mathbf H}_{\mathcal S}\mathbf W_e^T+\mathbf 1_K\mathbf b_e^T+\mathbf E_{e,\mathcal S}\in\mathbb R^{K\times D_e},
\label{eq:enc_input}
\end{equation}
where $\mathbf W_e$ and $\mathbf b_e$ are learned projection parameters, $\mathbf 1_q$ is the $q$-dimensional all-ones vector, and $\mathbf E_{e,\mathcal S}$ contains the observed-port positional encodings.

The noise variance is embedded as
\begin{equation}
\mathbf c_\sigma=\operatorname{MLP}\!\left([\sin(\boldsymbol\nu\log_{10}\sigma^2)^T,\cos(\boldsymbol\nu\log_{10}\sigma^2)^T]^T\right)\in\mathbb R^{D_c},
\label{eq:noise_embed}
\end{equation}
where $\boldsymbol\nu\in\mathbb R^{D_c/2}$ is fixed. It modulates both stages through
\begin{equation}
\operatorname{AdaLN}(\mathbf x,\mathbf c_\sigma)=[1+\boldsymbol\gamma_\sigma(\mathbf c_\sigma)]\odot\operatorname{LN}(\mathbf x)+\boldsymbol\beta_\sigma(\mathbf c_\sigma),
\label{eq:adaln}
\end{equation}
where $\boldsymbol\gamma_\sigma$ and $\boldsymbol\beta_\sigma$ apply a sigmoid linear unit followed by zero-initialized affine projections. LN has no learned affine parameters in~\eqref{eq:adaln}.

\subsubsection{Sparse Encoding}
For $\ell=1,\ldots,L_e$, multi-head self-attention (MHSA) and a feed-forward network (FFN) update the $K$ tokens as
\begin{align*}
\bar{\mathbf X}^{(\ell)}&=\operatorname{AdaLN}\!\left(\mathbf X^{(\ell-1)}+\operatorname{MHSA}_{\ell}(\mathbf X^{(\ell-1)}),\mathbf c_\sigma\right),\\
\mathbf X^{(\ell)}&=\operatorname{AdaLN}\!\left(\bar{\mathbf X}^{(\ell)}+\operatorname{FFN}_{\ell}(\bar{\mathbf X}^{(\ell)}),\mathbf c_\sigma\right).
\end{align*}
The sparse memory and full-grid queries are given by
\begin{align*}
\mathbf M&=\mathbf X^{(L_e)}\mathbf W_m^T+\mathbf 1_K\mathbf b_m^T+\mathbf E_{d,\mathcal S}\in\mathbb R^{K\times D_d},\\
\mathbf Q^{(0)}&=\mathbf 1_N\mathbf q_0^T+\mathbf E_d\in\mathbb R^{N\times D_d}.
\end{align*}
The parameters $\mathbf W_m$ and $\mathbf b_m$ project the encoder output, $\mathbf q_0$ is the shared query, and $\mathbf E_{d,\mathcal S}$ selects from the full-grid positional encoding $\mathbf E_d$ the rows indexed by $\mathcal S$.

\subsubsection{Cross-Attention Decoding}
For $\ell=1,\ldots,L_d$, each decoder block updates the dense queries by
\begin{align}
\mathbf C^{(\ell)}&=\operatorname{CrossAttn}_{\ell}(\mathbf Q^{(\ell-1)},\mathbf M,\mathbf M),\notag\\
\bar{\mathbf Q}^{(\ell)}&=\operatorname{AdaLN}\!\left(\mathbf Q^{(\ell-1)}+\mathbf C^{(\ell)},\mathbf c_\sigma\right),\\
\mathbf Q^{(\ell)}&=\operatorname{AdaLN}\!\left(\bar{\mathbf Q}^{(\ell)}+\operatorname{ConvFFN}_{2D,\ell}(\bar{\mathbf Q}^{(\ell)}),\mathbf c_\sigma\right).
\label{eq:s2d_block}
\end{align}
$\mathbf M$ supplies both keys and values, giving an $N\times K$ attention map.
ConvFFN expands the features, reshapes them to the $N_x\times N_y$ grid, applies a $3\times3$ depthwise convolution, and projects them back to $D_d$.
A linear head then produces
\begin{equation*}
\hat{\mathbf H}=\mathbf Q^{(L_d)}\mathbf W_o^T+\mathbf 1_N\mathbf b_o^T\in\mathbb R^{N\times2M},
\end{equation*}
yielding attention complexity $O(K^2+NK)$ without $N\times N$ decoder self-attention.
\endgroup

\subsection{Training Strategy and Policy Optimization}
\label{sec:training}

Phase~1 trains CEN with random observation masks. Phase~2 freezes CEN as the reward evaluator for APN optimization.

\subsubsection{Phase~1: CEN Pre-Training}
For each mini-batch, one observation ratio and SNR are sampled, while the port mask and noise realization are independently generated for each sample.
CEN minimizes the masked normalized mean squared error (NMSE) in linear scale
\begin{equation}
\mathcal L_{\rm CEN}=\frac{1}{B}\sum_{b=1}^{B}
\frac{\|\hat{\mathbf H}_{b,\bar{\mathcal S}_b}-\mathbf H_{b,\bar{\mathcal S}_b}\|_F^2}
{\max(\|\mathbf H_{b,\bar{\mathcal S}_b}\|_F^2,\epsilon)},
\label{eq:cen_loss}
\end{equation}
where $B$ is the mini-batch size, $\mathcal S_b$ is the observed-port set for sample $b$, $\bar{\mathcal S}_b=\mathcal N\setminus\mathcal S_b$, and $\epsilon$ ensures numerical stability.
The masked objective focuses CEN on extrapolating unobserved ports. Observed rows are replaced by their measurements in the final system output.

\subsubsection{Phase~2: Policy-Gradient Optimization of APN}

APN optimization is formulated as a contextual combinatorial bandit, a single-step reinforcement learning problem with discrete subset actions.
A realization $\xi$ comprises the channel, noise, and observation budget $\rho$.
From $\chi(\xi)=(\tilde{\mathbf H}_{\mathcal A},\rho)$, APN selects $\mathcal S_s$ containing $K_s$ additional ports.
The frozen CEN reconstructs the channel and supplies a terminal reward without a state transition.

To train the discrete selector without subset labels, the logits in~\eqref{eq:logits} define a stochastic policy $\pi_\phi$ over ordered sequences of $K_s$ distinct ports.
At draw $k$, the eligible set is $\mathcal R_k=(\mathcal N\setminus\mathcal A)\setminus\{a_1,\ldots,a_{k-1}\}$. The policy selects port $i\in\mathcal R_k$ with probability
\begin{equation}
p_\phi(a_k=i\mid a_{1:k-1},\chi)
=\frac{\exp(l_{\phi,i}/\tau)}
{\sum_{j\in\mathcal R_k}\exp(l_{\phi,j}/\tau)},
\quad i\in\mathcal R_k.
\label{eq:sequential_policy}
\end{equation}
The temperature $\tau>0$ controls exploration and is annealed across epochs but fixed within each rollout. For $\mathbf a=(a_1,\ldots,a_{K_s})$, the joint log-probability is $\log\pi_\phi(\mathbf a\mid\chi)=\sum_{k=1}^{K_s}\log p_\phi(a_k\mid a_{1:k-1},\chi)$, where $\tau$ is omitted from the notation.
All $K_s$ ports are selected before measurement, and the reward depends only on $\mathcal S_s=\{a_1,\ldots,a_{K_s}\}$.

For each sampled $\mathcal S_s$, the measured rows replace $\hat{\mathbf H}_{\mathcal S}$ to form the fused estimate $\check{\mathbf H}$.
During policy training, ground-truth $\mathbf H$ defines the reward, whose expectation APN maximizes
\begin{align}
r&=-10\log_{10}
\max\!\left(
\frac{\|\check{\mathbf H}-\mathbf H\|_F^2}
{\max(\|\mathbf H\|_F^2,\epsilon)},\epsilon\right),
\label{eq:apn_reward}\\
J(\phi)&=\mathbb E_{\xi}\,
\mathbb E_{\mathbf a\sim\pi_{\phi}(\cdot\mid\chi(\xi))}
\big[r(\mathcal S_s(\mathbf a),\xi)\big].
\label{eq:apn_objective}
\end{align}
For the discrete action, the log-derivative identity yields the REINFORCE gradient
\begin{equation}
\begin{aligned}
\nabla_\phi J(\phi)
&=\mathbb E_{\xi,\mathbf a}
\!\left[\big(r(\mathcal S_s(\mathbf a),\xi)-b\big)\right.\\[-1mm]
&\hspace{16mm}\left.\times
\nabla_\phi\log\pi_\phi(\mathbf a\mid\chi(\xi))\right],
\end{aligned}
\label{eq:policy_gradient}
\end{equation}
where $b$ is independent of the current action conditional on $\xi$.
For each $\xi_b$, $Q$ rollouts estimate~\eqref{eq:policy_gradient} using $b_{b,q}=(1-\mu_{\rm SC})\bar r_{b,q}^{\rm LOO}+\mu_{\rm SC}r_{b,g}$, where $\bar r_{b,q}^{\rm LOO}=(Q-1)^{-1}\sum_{q'\ne q}r_{b,q'}$ is the leave-one-out mean and $r_{b,g}$ is the self-critical greedy Top-$K_s$ reward. With mixture weight $\mu_{\rm SC}\in[0,1]$ and normalized advantage $\bar A_{b,q}=(r_{b,q}-b_{b,q})/s_{\rm EMA}$, APN minimizes the entropy-regularized policy-gradient surrogate
\begin{equation}
\mathcal L_{\rm APN}=-\frac{1}{BQ}\sum_{b=1}^{B}\sum_{q=1}^{Q}
\bar A_{b,q}\log\pi_\phi(\mathbf a_{b,q}\mid\chi_b)
-\lambda_{\mathcal H}\widehat{\mathcal H}.
\label{eq:total_loss}
\end{equation}
The context is $\chi_b=\chi(\xi_b)$. The scale $s_{\rm EMA}$ is the exponentially weighted root mean square of past advantages. Advantages are detached, and $\lambda_{\mathcal H}$ weights the mean per-draw entropy $\widehat{\mathcal H}$. Finally, fine-tuning a CEN copy on frozen-APN masks using~\eqref{eq:cen_loss} yields APN+CEN-FT. Inference uses hard Top-$K_s$ selection in~\eqref{eq:active_selection}.

\section{Simulation Results}
\label{sec:simulation}

\subsection{Simulation Setup and Implementation Details}

The MA grid contains $N_x\!=\!16$ by $N_y\!=\!32$ ports with spacing $\delta\!=\!\lambda/15$ at $f_c\!=\!3.5$\,GHz, and the BS uses an $M\!=\!8$ half-wavelength-spaced ULA.
Channels follow~\eqref{eq:channel_model}, with selected statistics from the 3rd Generation Partnership Project (3GPP) TR~38.901 urban microcell street-canyon scenario~\cite{3GPP38901}. The BS and UE are 10 to 100\,m apart.
The LoS/NLoS state is sampled for each realization. The initial cluster count is drawn from 6--12 for LoS and 6--19 for NLoS, with $R=20$ rays per cluster. Cluster powers, ray angles, and the LoS Rician factor are randomized, and ray phases are independently drawn from $\mathcal U[-\pi,\pi)$. Each channel matrix is normalized to unit average power.
The $K_a\!=\!8$ anchors form a $2\!\times\!4$ interior sub-grid at zero-based rows $\{3,12\}$ and columns $\{5,12,19,26\}$.

APN uses $D_a\!=\!128$, $L_{\mathrm{enc}}^{\mathrm{APN}}\!=\!3$ four-head anchor-encoder layers, followed by a one-layer four-head grid refiner.
CEN comprises $L_e\!=\!4$ encoder blocks with $D_e\!=\!256$ and $L_d\!=\!2$ decoder blocks with $D_d\!=\!128$, all using eight attention heads.
The dataset contains 24{,}000 training, 3{,}000 validation, and 6{,}000 test channel realizations. Both phases sample nominal ratios from $\mathcal U[0.03,0.15]$ and $\mathrm{SNR}_{\rm dB}\sim\mathcal U[0,25]$.
Phase~1 trains CEN for 250 epochs with AdamW and batch size 64, while Phase~2 trains APN for 120 epochs with Adam, batch size 32, and $Q\!=\!8$ rollouts.
The two phases use warmup followed by cosine learning-rate decay from $1.5\!\times\!10^{-4}$ to $10^{-6}$ and from $5\!\times\!10^{-4}$ to $10^{-5}$, respectively.
During Phase~2, $\tau$ and $\lambda_{\mathcal H}$ decay from $1.5$ and $0.02$ to $0.3$ and $0.001$, while $\mu_{\rm SC}$ increases from $0$ to $0.5$ over 20 epochs.
APN+CEN-FT fine-tunes CEN for 20 epochs using frozen-APN masks.
Tests use nominal $\rho\in\{3,5,\ldots,15\}\%$ and $\mathrm{SNR}_{\rm dB}\in\{0,2.5,\ldots,25\}$. NMSE is averaged over channels in dB, with equal weighting across conditions for grid-wide means. Fused and masked NMSE evaluate the full grid after measurement insertion and unobserved ports, respectively.

\begin{figure}[t]
\centering
\setlength{\abovecaptionskip}{2pt}
 \includegraphics[width=\columnwidth]{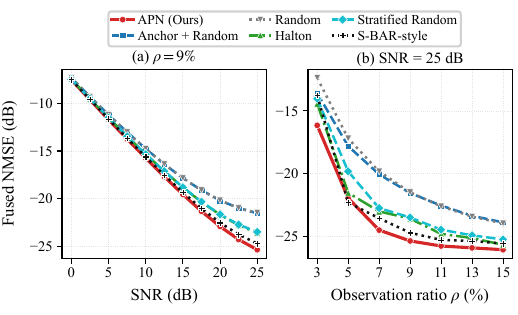} 
\vspace{-18pt}
\caption{Placement-only comparison under a common frozen CEN and identical test conditions. Fused NMSE (a) versus SNR at $\rho=9\%$ and (b) versus observation ratio at SNR $=25$\,dB.}
\label{fig:sampling_results}
\end{figure}

\subsection{Performance Comparison}

\textit{1) Pilot-placement performance:}
To evaluate adaptive pilot placement, we fix the proposed CEN as the reconstruction backbone and compare APN with anchor-plus-random, Random, Halton, stratified random, and sampling based on the successive Bayesian reconstructor (S-BAR) under identical test channels and noise realizations.
All methods observe exactly $K=\operatorname{round}(\rho N)$ distinct ports. APN budget conditioning uses the realized ratio $K/N$. APN and anchor-plus-random share the same eight anchors but allocate the remaining budget by learned and random selection, respectively, which isolates the contribution of the learned policy. Comparing Random with anchor-plus-random isolates the effect of the fixed anchors.
Halton sampling maps a deterministic 2D low-discrepancy sequence to distinct ports for approximately uniform spatial coverage. Stratified random distributes samples across spatial blocks, and S-BAR-style sampling~\cite{zhang2025sbar} sequentially selects unused ports with the largest posterior variance, using training-set covariance and a validation-selected design SNR.

Fig.~\ref{fig:sampling_results}(a) plots fused NMSE versus SNR at $\rho=9\%$. APN consistently achieves the lowest NMSE across the entire SNR range.
At 25\,dB, APN reaches $-25.369$\,dB, outperforming anchor-plus-random and Random by $3.822$ and $3.880$\,dB, respectively. Halton, stratified random, and S-BAR attain $-23.587$, $-23.497$, and $-24.719$\,dB, respectively.
The gain over Random grows from $0.200$\,dB at 0\,dB to $3.880$\,dB at 25\,dB, showing that pilot placement becomes more influential as measurement noise subsides.

Fig.~\ref{fig:sampling_results}(b) further compares the six strategies as a function of $\rho$ at SNR $=25$\,dB.
At $\rho=3\%$, APN improves upon anchor-plus-random and Random by $2.573$ and $3.786$\,dB, respectively. At $\rho=5\%$, these gains increase to $4.150$ and $4.765$\,dB, although S-BAR exceeds APN by $0.343$\,dB.
As $\rho$ increases, denser sampling gradually narrows the gap. APN nevertheless gives the lowest NMSE at six of the seven observation ratios, leads S-BAR by $0.651$\,dB at $\rho=9\%$, and retains a $2.090$\,dB gain over Random at $\rho=15\%$.

\begin{figure}[t]
\centering
\setlength{\abovecaptionskip}{2pt}
 \includegraphics[width=\columnwidth]{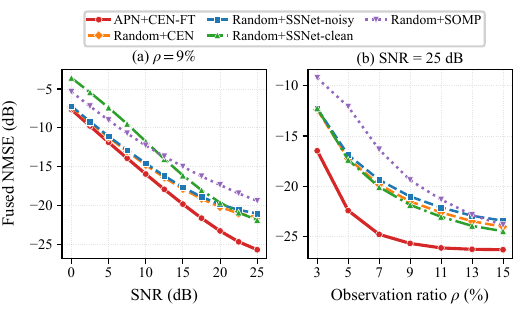} 
\vspace{-18pt}
\caption{End-to-end comparison under identical test channels, observation budgets, and noise realizations. Fused NMSE (a) versus SNR at $\rho=9\%$ and (b) versus observation ratio at SNR $=25$\,dB.}
\label{fig:method_results}
\end{figure}

\textit{2) End-to-end performance:}
Fig.~\ref{fig:sampling_results} isolates pilot placement using the frozen CEN, whereas Fig.~\ref{fig:method_results} evaluates the final APN+CEN-FT system against four random-sampling baselines under identical test channels, observation budgets, and noise realizations. Random+CEN evaluates the proposed reconstruction network without adaptive placement. Random+SSNet-noisy uses matched noisy training, Random+SSNet-clean follows the original noise-free protocol, and Random+SOMP uses simultaneous orthogonal matching pursuit (SOMP) as a model-based reference. These four baselines share random masks to isolate reconstruction quality.
For a controlled comparison, SSNet matches CEN in encoder/decoder dimensions (256/128), depths (4/2), and head count (8), while alternating mixture-of-experts and standard FFN blocks in its encoder. SSNet-noisy also shares CEN's data splits, training ranges, loss, and schedule.
SOMP~\cite{feng2026deepa} jointly reconstructs the eight BS antenna channels using a $64\!\times\!64$ direction-cosine dictionary and least-squares updates. A noise-based residual threshold determines stopping, with the threshold factor and a 32-atom cap selected on the validation set. No off-grid refinement or true path-count input is used. APN+CEN-FT instead uses APN-selected ports and the adapted CEN.

Fig.~\ref{fig:method_results}(a) plots fused NMSE versus SNR at $\rho=9\%$. Under common random masks, Random+CEN outperforms Random+SSNet-noisy by $0.105$--$0.491$\,dB across the SNR range. Random+SSNet-clean exceeds Random+CEN only at 25\,dB by $0.345$\,dB, consistent with its noise-free training.
APN+CEN-FT remains superior across the SNR range, and its gain over Random+CEN increases from $0.327$\,dB at 0\,dB to $4.161$\,dB at 25\,dB. At $\rho=9\%$ and 25\,dB, APN+CEN-FT reaches $-25.651$\,dB and outperforms Random+SSNet-noisy, Random+SSNet-clean, and Random+SOMP by $4.651$, $3.816$, and $6.273$\,dB, respectively.

Fig.~\ref{fig:method_results}(b) further compares the methods over the observation-ratio range at SNR $=25$\,dB. APN+CEN-FT remains best throughout the range.
Its gain over Random+CEN peaks at $5.154$\,dB for $\rho=5\%$ and remains $2.272$\,dB at $\rho=15\%$. The decreasing gap at larger $\rho$ reflects the broader spatial coverage provided by denser random sampling and confirms the greater value of adaptive placement under tight observation budgets.
\begin{figure}[t]
\centering
\setlength{\abovecaptionskip}{2pt}
\includegraphics[width=\columnwidth]{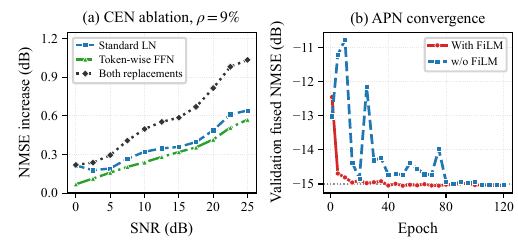}
\vspace{-18pt}
\caption{Component ablations. (a) Masked-NMSE increase over full CEN at $\rho=9\%$. (b) APN validation convergence with and without FiLM, with one training run per curve.}
\label{fig:component_ablation}
\end{figure}

\subsection{Ablation, Complexity, and Robustness}

Replacing noise-AdaLN with standard LayerNorm, ConvFFN with a token-wise FFN, or both degrades accuracy across the full test grid, supporting noise conditioning and local spatial processing. Fig.~\ref{fig:component_ablation}(a) illustrates these effects. {Fig.~\ref{fig:component_ablation}(b) shows faster early convergence with FiLM, though training randomness may affect single runs.} Fine-tuning CEN on frozen-APN masks further reduces mean fused NMSE by $0.194$\,dB.

CEN improves matched-training reconstruction with $19.4\%$ fewer parameters than SSNet at comparable computational cost. Table~\ref{tab:ablation_complexity} counts two floating-point operations (FLOPs) per multiply-add. Across the tested SNR and observation budgets, RTX 4090 mean single-sample computational latency is $2.051$--$2.392$\,ms for SSNet and $3.336$--$3.949$\,ms for APN+CEN-FT, including APN computation. Pilot acquisition and RF switching are excluded.

\begin{table}[t]
\caption{Parameter count and computational cost.}
\label{tab:ablation_complexity}
\centering
\footnotesize

\setlength{\tabcolsep}{6pt}
\renewcommand{\arraystretch}{1.15}
\begin{tabular}{ccccc}
\hline
\multirow{2}{*}{Model} & \multicolumn{1}{c|}{\multirow{2}{*}{Params. (M)}} & \multicolumn{3}{c}{GFLOPs}\\
\cline{3-5}
 & \multicolumn{1}{c|}{} & $\rho=3\%$ & $\rho=9\%$ & $\rho=15\%$\\
\hline
CEN & 5.442 & 0.425 & 0.577 & 0.730\\
SSNet & 6.750 & 0.366 & 0.564 & 0.761\\
APN & 0.708 & 0.047 & 0.047 & 0.047\\
APN+CEN & 6.150 & 0.472 & 0.624 & 0.777\\
\hline
\end{tabular}
\end{table}

Without retraining, CEN retains mean masked-NMSE gains of $0.172$--$0.441$\,dB over SSNet under initial cluster counts of 2--5 or 20--25 and angular-spread scales of 0.5 or 1.5. With a common frozen CEN, APN retains mean fused-NMSE gains of $1.222$--$1.611$\,dB over anchor-plus-random and $0.300$--$0.363$\,dB over S-BAR-style sampling under the same shifts. Under port-spacing mismatch, changing spacing from $\lambda/15$ to $\lambda/18$ or $\lambda/12$ increases CEN's mean masked NMSE by $2.242$ and $9.506$\,dB, respectively. Its advantages over SSNet remain $0.682$ and $0.632$\,dB, respectively. For estimated SNRs within the training range, $\pm1$\,dB noise-power errors increase mean masked NMSE by at most $0.132$\,dB.

\section{Conclusion}
\label{sec:conclusion}
We proposed a two-stage DRL-enabled framework that integrates adaptive pilot placement with channel extrapolation in MA systems.
The results demonstrate the benefits of learned placement under limited observation budgets and confirm the contributions of noise conditioning and local spatial processing to reconstruction accuracy.
Future work will consider varying port geometries and switching and movement delays, as well as joint pilot placement and precoding for wideband multiuser MA systems.

\balance

\bibliographystyle{IEEEtran} \bibliography{refs}

@IEEEtranBSTCTL{IEEEexample:BSTcontrol,
  CTLuse_forced_etal = "yes",
  CTLmax_names_forced_etal = "3",
  CTLnames_show_etal = "1",
  CTLdash_repeated_names = "no"
}

@article{zhuModelingPerformanceAnalysis2024,
  title = {Modeling and Performance Analysis for Movable Antenna Enabled Wireless Communications},
  author = {Zhu, Lipeng and Ma, Wenyan and Zhang, Rui},
  year = 2024,
  month = jun,
  journal = {IEEE Trans. Wireless Commun.},
  volume = {23},
  number = {6},
  pages = {6234--6250},
  doi = {10.1109/TWC.2023.3330887}
}

@article{dong2026movable,
  title = {Movable Antenna for Wireless Communications: Prototyping and Experimental Results},
  author = {Dong, Zhenjun and Zhou, Zhiwen and Xiao, Zhiqiang and Zhang, Chaoyue and Li, Xinrui and Min, Hongqi and Zeng, Yong and Jin, Shi and Zhang, Rui},
  year = 2026,
  journal = {IEEE Trans. Wireless Commun.},
  volume = {25},
  pages = {6586--6599},
  doi = {10.1109/TWC.2025.3625559}
}

@article{zhang2026deep,
  title = {A Deep Learning Framework for Joint Channel Acquisition and Communication Optimization in Movable Antenna Systems},
  author = {Zhang, Ruizhi and Zhang, Yuchen and Zhu, Lipeng and Zhang, Ying and Zhang, Rui},
  year = 2026,
  journal = {IEEE Trans. Wireless Commun.},
  volume = {25},
  pages = {14471--14485},
  doi = {10.1109/TWC.2026.3671979}
}

@article{xiao2024channel,
  title = {Channel Estimation for Movable Antenna Communication Systems: A Framework Based on Compressed Sensing},
  author = {Xiao, Zhenyu and Cao, Songqi and Zhu, Lipeng and Liu, Yanming and Ning, Boyu and Xia, Xiang-Gen and Zhang, Rui},
  year = 2024,
  month = sep,
  journal = {IEEE Trans. Wireless Commun.},
  volume = {23},
  number = {9},
  pages = {11814--11830},
  doi = {10.1109/TWC.2024.3385110}
}

@article{feng2026deepa,
  title = {Deep Learning Based Channel Estimation and Beamforming in Movable Antenna Systems},
  author = {Feng, Kaijun and Wan, Ziwei and Liao, Anwen and Ma, Wenyan and Zhu, Lipeng and Xiao, Zhenyu and Gao, Zhen and Zhang, Rui},
  year = 2026,
  journal = {IEEE Trans. Veh. Technol.},
  volume = {75},
  number = {8},
  pages = {18743--18748},
  month = aug,
  doi = {10.1109/TVT.2026.3678656}
}

@article{gao2026ssnet,
  title = {{SSNet}: Flexible and Robust Channel Extrapolation for Fluid Antenna Systems Enabled by a Self-Supervised Learning Framework},
  author = {Gao, Yuan and Liu, Yiming and Yu, Runze and Liu, Shengli and Jin, Yanliang and Zhang, Shunqing and Xu, Shugong and Chu, Xiaoli},
  year = 2026,
  journal = {IEEE J. Sel. Areas Commun.},
  volume = {44},
  pages = {1276--1289},
  doi = {10.1109/JSAC.2025.3619472}
}

@article{zhang2024learninginduced,
  title = {Learning-Induced Channel Extrapolation for Fluid Antenna Systems Using Asymmetric Graph Masked Autoencoder},
  author = {Zhang, Haibin and Wang, Jiale and Wang, Chao and Wang, Cheng-Cai and Wong, Kai-Kit and Wang, Bin and Chae, Chan-Byoung},
  year = 2024,
  month = jun,
  journal = {IEEE Wireless Commun. Lett.},
  volume = {13},
  number = {6},
  pages = {1665--1669},
  doi = {10.1109/LWC.2024.3386153}
}

@inproceedings{tang2025accurate,
  title = {Accurate and Fast Channel Estimation for Fluid Antenna Systems with Diffusion Models},
  booktitle = {Proc. IEEE Global Commun. Conf. (GLOBECOM)},
  author = {Tang, Erqiang and Guo, Wei and He, Hengtao and Song, Shenghui and Zhang, Jun and Letaief, Khaled B.},
  year = 2025,
  month = dec,
  pages = {2066--2071},
  address = {Taipei, Taiwan},
  doi = {10.1109/GLOBECOM59602.2025.11432492}
}

@inproceedings{vaswani2017attention,
  author = {Vaswani, Ashish and Shazeer, Noam and Parmar, Niki and Uszkoreit, Jakob and Jones, Llion and Gomez, Aidan N. and Kaiser, {\L}ukasz and Polosukhin, Illia},
  title = {Attention Is All You Need},
  booktitle = {Proc. Adv. Neural Inf. Process. Syst.},
  volume = {30},
  pages = {5998--6008},
  year = {2017},
  address = {Long Beach, CA, USA}
}

@article{kim2023deep,
  author  = {Kim, K. and others},
  title   = {Deep Reinforcement Learning for Channel Estimation in {RIS}-Aided Wireless Networks},
  journal = {IEEE Commun. Lett.},
  volume  = {27},
  number  = {8},
  pages   = {2053--2057},
  month   = aug,
  year    = {2023},
  doi     = {10.1109/LCOMM.2023.3280821}
}

@techreport{3GPP38901,
  author      = {{3rd Generation Partnership Project (3GPP)}},
  title       = {Study on channel model for frequencies from 0.5 to 100 {GHz}},
  institution = {{3GPP}},
  type        = {Tech. Rep.},
  number      = {38.901, V. 19.4.0},
  version     = {19.4.0},
  year        = {2026},
  month       = jun
}

@article{zhang2025sbar,
  author = {Zhang, Zijian and Zhu, Jieao and Dai, Linglong and Heath, Robert W., Jr.},
  title = {Successive {Bayesian} Reconstructor for Channel Estimation in Fluid Antenna Systems},
  journal = {IEEE Trans. Wireless Commun.},
  volume = {24},
  number = {3},
  pages = {1992--2006},
  month = mar,
  year = {2025},
  doi = {10.1109/TWC.2024.3515135}
}

@article{new2025oversampling,
  author = {New, Wee Kiat and Wong, Kai-Kit and Xu, Hao and Ghadi, Farshad Rostami and Murch, Ross and Chae, Chan-Byoung},
  title = {Channel Estimation and Reconstruction in Fluid Antenna System: Oversampling is Essential},
  journal = {IEEE Trans. Wireless Commun.},
  volume = {24},
  number = {1},
  pages = {309--322},
  month = jan,
  year = {2025},
  doi = {10.1109/TWC.2024.3491507}
}

@article{li2026embodied,
  author = {Li, Zhuoran and Gao, Zhen and Liu, Xinhua and Wang, Zheng and Zhou, Xiaotian and Liu, Lei and Wu, Yongpeng and Feng, Wei and Huang, Yongming},
  title = {Large Model Enabled Embodied Intelligence for {6G} Integrated Perception, Communication, and Computation Network},
  journal = {Chinese J. Electron.},
  year = {2026},
  volume = {35},
  number = {5},
  pages = {1--25},
  month = sep,
  doi = {10.23919/cje.2025.00.470}
}

@article{liu2025nearspace,
  author = {Liu, Xinhua and Gao, Zhen and Wan, Ziwei and Wu, Zhonghuai and Li, Tuan and Mao, Tianqi and Liang, Xiao and Zheng, Dezhi and Zhang, Jun},
  title = {Toward Near-Space Communication Network in the {6G} and Beyond Era},
  journal = {Space: Science \& Technology},
  year = {2025},
  volume = {5},
  month = {{Art.} no. 0337, 29 Sep.},
  eid = {0337},
  doi = {10.34133/space.0337}
}

@article{li2026tridomain,
  author = {Li, Yining and Wan, Ziwei and Gao, Zhen and Ying, Keke and Zhu, Lipeng and Zhang, Rui},
  title = {Tri-Domain Multiuser {MIMO} Precoding Optimization and Channel Estimation with {Spatial-EM} Reconfigurable Antenna},
  journal = {IEEE Trans. Wireless Commun.},
  year = {2026},
  month = {early access, Oct.},
  note = {doi: 10.1109/TWC.2026.3743386},
  doi = {10.1109/TWC.2026.3743386}
}

@article{sun2026nearfield,
  author = {Sun, Chongjia and Wan, Ziwei and Zhu, Lipeng and Xiao, Zhenyu and Gao, Zhen and Zhang, Rui},
  title = {Movable Antenna for Integrating Near-Field Channel Estimation and Localization},
  journal = {IEEE Trans. Veh. Technol.},
  year = {2026},
  volume = {75},
  number = {8},
  pages = {18461--18466},
  month = aug,
  doi = {10.1109/TVT.2026.3669616}
}

@article{gao2023integrated,
  author = {Gao, Zhen and Wan, Ziwei and Zheng, Dezhi and Tan, Shufeng and Masouros, Christos and Ng, Derrick Wing Kwan and Chen, Sheng},
  title = {Integrated Sensing and Communication With {mmWave} Massive {MIMO}: A Compressed Sampling Perspective},
  journal = {IEEE Trans. Wireless Commun.},
  year = {2023},
  volume = {22},
  number = {3},
  pages = {1745--1762},
  month = mar,
  doi = {10.1109/TWC.2022.3206614}
}

@article{wan2021holographic,
  author = {Wan, Ziwei and Gao, Zhen and Gao, Feifei and Di Renzo, Marco and Alouini, Mohamed-Slim},
  title = {Terahertz Massive {MIMO} With Holographic Reconfigurable Intelligent Surfaces},
  journal = {IEEE Trans. Commun.},
  year = {2021},
  volume = {69},
  number = {7},
  pages = {4732--4750},
  month = jul,
  doi = {10.1109/TCOMM.2021.3064949}
}

@article{wan2026ocdm,
  author = {Wan, Ziwei and Gao, Zhen and H{\'e}liot, Fabien and Luo, Qu and Xiao, Pei and Zhang, Haiyang and Masouros, Christos and Eldar, Yonina C. and Chen, Sheng},
  title = {Ultra-Massive {MIMO} With Orthogonal Chirp Division Multiplexing for Near-Field Sensing and Communication Integration},
  journal = {IEEE Trans. Commun.},
  year = {2026},
  volume = {74},
  pages = {10155--10172},
  month = jun,
  doi = {10.1109/TCOMM.2026.3704230}
}

\vfill

\end{document}